%% file: main.tex
\pdfoutput=1
\documentclass[manuscript,nonacm]{acmart}

\ifdefined\pdfsuppressptexinfo\pdfsuppressptexinfo=-1\fi

\setcopyright{none}
\renewcommand\footnotetextcopyrightpermission[1]{}
\makeatletter\let\hyxmp@parse@acmart\relax\makeatother

\usepackage{tikz}
\usetikzlibrary{arrows.meta, positioning, calc}

\newcommand{\sysname}{Mystoria}

\acmConference[ASSETS '26]{The 28th International ACM SIGACCESS Conference on Computers and Accessibility}{October 2026}{Location TBD}
\acmYear{2026}
\acmDOI{XXXXXXX.XXXXXXX}
\acmISBN{978-1-4503-XXXX-X/2026/10}

\hypersetup{pdflang=en-US}

\begin{document}

\title{\sysname{}: Social Stories\texorpdfstring{\texttrademark}{} for Autistic Children Personalized Using Generative AI}

\author{Jui-Lin Yu}
\orcid{0009-0006-0852-496X}
\email{krisyu@uw.edu}
\affiliation{%
  \department{Computing and Software Systems}
  \institution{University of Washington Bothell}
  \city{Bothell}
  \state{Washington}
  \country{USA}}

\author{Dong Si}
\orcid{0000-0001-7039-2589}
\email{dongsi@uw.edu}
\affiliation{%
  \department{Computing and Software Systems}
  \institution{University of Washington Bothell}
  \city{Bothell}
  \state{Washington}
  \country{USA}}

\author{Hansel Ong}
\email{ohansel@uw.edu}
\affiliation{%
  \department{Computing and Software Systems}
  \institution{University of Washington Bothell}
  \city{Bothell}
  \state{Washington}
  \country{USA}}

\author{Annuska Zolyomi}
\email{annuska@uw.edu}
\affiliation{%
  \department{Computing and Software Systems}
  \institution{University of Washington Bothell}
  \city{Bothell}
  \state{Washington}
  \country{USA}}

\input{sections/00-abstract}



\input{floats/fig-teaser}

\maketitle

\input{sections/01-introduction}
\input{sections/03-system}
\input{sections/04-study}
\input{sections/07-conclusion}

\bibliographystyle{ACM-Reference-Format}
\bibliography{references}

\end{document}

%% file: sections/00-abstract.tex
\begin{abstract}
A Social Story\texttrademark{} is a short narrative that helps an autistic child understand and
prepare for an everyday situation, such as a first day at a new school.
Well-formed Social Stories follow Carol Gray's Social Story guidelines, yet
creating one is difficult for caregivers, and generative AI may be able to help. We introduce \sysname{}, an iOS and iPadOS app
for creating a Social Story by hand or with AI assistance, illustrating it with
photos, AI images, or picture symbols, narrating it with a recording of a
familiar voice, and reading and sharing it with the child and the people who
support them. We conducted a preliminary study in which four parents of autistic children each
created one story by hand and one with AI assistance; they reported high satisfaction with the app overall
and valued making a story personal, keeping control of the wording, and recording
their own voice. On supported devices, \sysname{} can also generate the story text on
the device. This on-device path
runs locally and offline, mitigating some of the privacy concerns parents raised
about cloud-based authoring.
\end{abstract}

%% file: floats/fig-teaser.tex
\begin{teaserfigure}
  \centering
  \includegraphics[width=\textwidth]{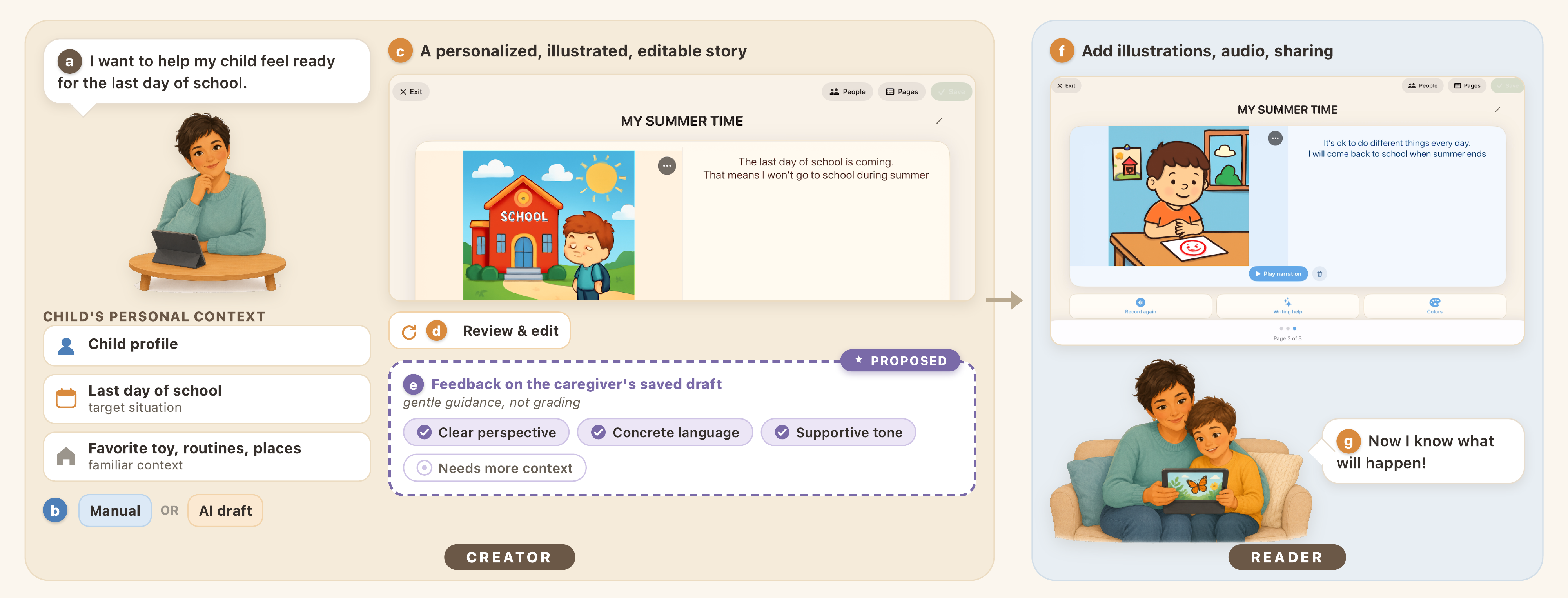}
  \caption{One example flow in \sysname{}: a caregiver creates a personalized
  Social Story for their autistic child and reads it with them. On the
  \emph{Creator} side, the caregiver gives the child's context and a target
  situation (a), chooses manual or AI-supported authoring (b), and reviews and
  edits the resulting illustrated story (c, d). On the \emph{Reader} side, the
  caregiver opens the finished story and plays its narration (f), then reads it
  with the child (g). Panel (e), dashed and tagged ``Proposed,'' is
  writing guidance we propose as future work; the current app does not show it.
  The story shown is a real, anonymized example from our study (a
  last-day-of-school transition).}
  \label{fig:teaser}
  \Description{A two-zone workflow collage: a caregiver creates a Social Story
  on the left and reads it with their child on the right. The left Creator zone
  shows an illustrated caregiver with a thought bubble reading, I want to help my
  child feel ready for the last day of school (a); cards for the child's personal
  context, Child profile, Last day of school as the target situation, and
  Favorite toy, routines, and places (a); a choice between Manual and
  AI-supported authoring (b); a real anonymized app screenshot of a personalized
  Social Story titled My Summer Time, with an illustration of a child in front of
  a school and the line, the last day of school is coming (c); and a Review and
  edit step (d). A separate panel, drawn dashed and tagged Proposed to mark it as
  future work rather than a current feature, is titled Feedback on the
  caregiver's saved draft and carries the labels Clear perspective, Concrete
  language, Supportive tone, and Needs more context (e). An arrow leads to the
  right Reader zone: a full app screen showing a page of the same story, a child
  drawing a smiley face with the line, It's ok to do different things every day,
  and a Play narration button (f); and an illustrated caregiver and child reading
  a tablet together, the child saying, Now I know what will happen (g).}
\end{teaserfigure}

%% file: sections/01-introduction.tex
\section{Introduction}
\label{sec:intro}

A Social Story\texttrademark{}\footnote{``Social Stories'' is a trademark of Carol Gray.} is a
short narrative that helps an autistic child understand and prepare for an
everyday situation, such as the first day at a new school or a
visit to the dentist~\cite{gray2010new}. By describing in plain, reassuring
language what will happen, what other people may do, and what the child can
expect, Social Stories help children make sense of unfamiliar situations, feel
less anxious, and rehearse new routines~\cite{graygarand1993,smith2021digitally}.
Creating a good Social Story, however, is difficult for
caregivers~\cite{castillo2026panama,lee2026autihero}. Many do not know the approach exists, how to begin writing one, or what it
should focus on for their child.
A well-formed story also follows established writing guidelines, most widely
those of Carol Gray, who introduced the approach. The guidelines keep a story
mostly descriptive rather than directive about what a child should
do~\cite{graygarand1993,gray2010new,gray2023sscriteria}, a form supported by
effectiveness research~\cite{test2011comprehensive}. Meeting these guidelines takes
training that most caregivers do not have, and unedited writing, including text
from general-purpose AI, often falls short of them~\cite{aksoy2026aivsteachers}.

A growing line of human-computer interaction (HCI) research applies generative AI to this task. AutiHero
generates personalized, multi-path narratives with text and
images~\cite{lee2026autihero}; BookMate~\cite{bookmate2023} and
StoryMate~\cite{chen2025characterizing} support drafting and reading with a cloud
language model; benchmark work generates stories at scale~\cite{ssgen2025}; and
commercial tools produce drafts from a short
prompt~\cite{magicschool-socialstories,socialstorycreator}. These systems focus on
content, and the deployed caregiver tools run in the cloud, sending a child's
personal details off the device. To keep that information local, we unite
manual and AI-assisted authoring with illustration, narration, reading, and
sharing in one app that can run text generation on the
device~\cite{nguyen2024slmsurvey}.

We introduce \sysname{}, an iOS and iPadOS app that helps a caregiver create a
Social Story by hand or with AI, illustrate it with photos, AI images, or picture
symbols, narrate it in a familiar voice, and read and share it
(Section~\ref{sec:system}). On supported devices, \sysname{} generates the story
text on-device with a small fine-tuned model, so the child's details stay local
and authoring works offline; image generation uses the cloud.

We report findings from a preliminary within-subjects study with four parents,
each of whom created one story by hand and one with AI assistance
(Section~\ref{sec:study}). We paired standard usability and acceptance measures
with an analysis of the stories the parents saved, and we checked how well each
followed Carol Gray's Social Story guidelines. The parents rated the app near the top of both
scales and valued personalizing a story, controlling the wording, and recording
their own voice. We also found an opportunity: AI-assisted drafts did not always follow
the guidelines, and some hand-written stories fell short too,
which suggests the app should offer writing guidance inside the editor for
both paths.

\noindent\textbf{Contributions.} This work makes two
contributions~\cite{wobbrock2016contributions}: (1) \sysname{}, an artifact
uniting manual and AI-assisted Social Story authoring in one app with an optional
on-device generation path; and (2) empirical findings that the app is usable
and acceptable and that drafts from both paths can drift from the guidelines,
motivating in-editor guidance.

%% file: sections/03-system.tex
\section{System Design}
\label{sec:system}

\sysname{} is an iOS and iPadOS app that supports a Social Story across its
whole lifecycle: creating it, illustrating and narrating it, reading it
with the child, and sharing it with the people who support them. Figure~\ref{fig:teaser}
shows the end-to-end workflow; we present the main screens below, with the
features they support.

\subsection{Creating, Illustrating, and Reading a Story}
\label{sec:system-story}
\noindent\textbf{Creating.} A caregiver can begin from a blank story, a
ready-made template, or an AI-assisted draft. In the \emph{manual} path the
caregiver writes each page directly. In the \emph{AI-assisted} path the caregiver
gives a topic, a short description of the situation, the child's age, and a
communication style, and the app returns a multi-page draft
(Figure~\ref{fig:shots}a). The caregiver can accept the draft, edit any page, or
regenerate it. Three one-tap rewrites can further simplify the wording, add
concrete detail, or break a page into steps.

\noindent\textbf{Illustrating and narrating.} Every page can carry an image and
audio (Figure~\ref{fig:shots}b). For an image, the caregiver can add a photo,
generate an AI illustration, or choose a symbol from Mulberry
Symbols~\cite{mulberrysymbols}, an augmentative and alternative communication
(AAC) pictogram set (Figure~\ref{fig:shots}c) for children who read with symbols. For audio, the caregiver can record their own
narration so the child hears a familiar voice, or use synthesized speech.

\noindent\textbf{Reading and sharing.} The child reads the finished story in a
simple reader designed to reduce distractions, turning pages and playing the
narration on request (Figure~\ref{fig:shots}d). Caregivers keep their stories in
a library (Figure~\ref{fig:shots}e) and can share a story with collaborators in
defined roles (owner, editor, and viewer), so a parent, teacher, or therapist can
work from the same story. A caregiver can also keep a care team of family members
and professionals (Figure~\ref{fig:shots}f) and track reading through sessions,
goals, and the child's mood. The app follows iOS accessibility
conventions~\cite{apple-accessibility} and offers adjustable text and display
settings.
\input{floats/fig-shots}

\subsection{On-Device and Cloud AI}
\label{sec:system-ai}
\sysname{} generates story text in the cloud or, on supported devices, on the
device itself with a small fine-tuned language
model~\cite{mlx-framework,lora-hu,ssgen2025,nguyen2024slmsurvey}.
This choice matters for privacy. A Social Story is built from a child's personal
details, the kind a caregiver puts in the prompt: the child's name and age,
sensory sensitivities, daily routines, school, and family. Even when a cloud
service meets child-data rules such as COPPA~\cite{coppa}, the cloud path still
sends this information off the device and may log it; the on-device path keeps it
local, so the model runs on the device, the child's details never leave it,
generation works offline, and no outside service logs the prompt. For a young,
sometimes non-speaking population whose information is especially sensitive, this
data minimization lets a wary caregiver still use AI assistance. The app still
generates images in the cloud, and for cloud text generation we rely on caregiver
guidance, asking them not to type identifying information into prompts, since the
app does not perform automatic redaction.

%% file: floats/fig-shots.tex
\begin{figure*}[htbp]
  \centering
  \newcommand{\shotc}[2]{%
    \begin{minipage}[t]{0.15\columnwidth}\centering
      \includegraphics[width=\linewidth]{figures/shot-#1.png}\\[2pt]
      {\scriptsize #2}\end{minipage}}
  \shotc{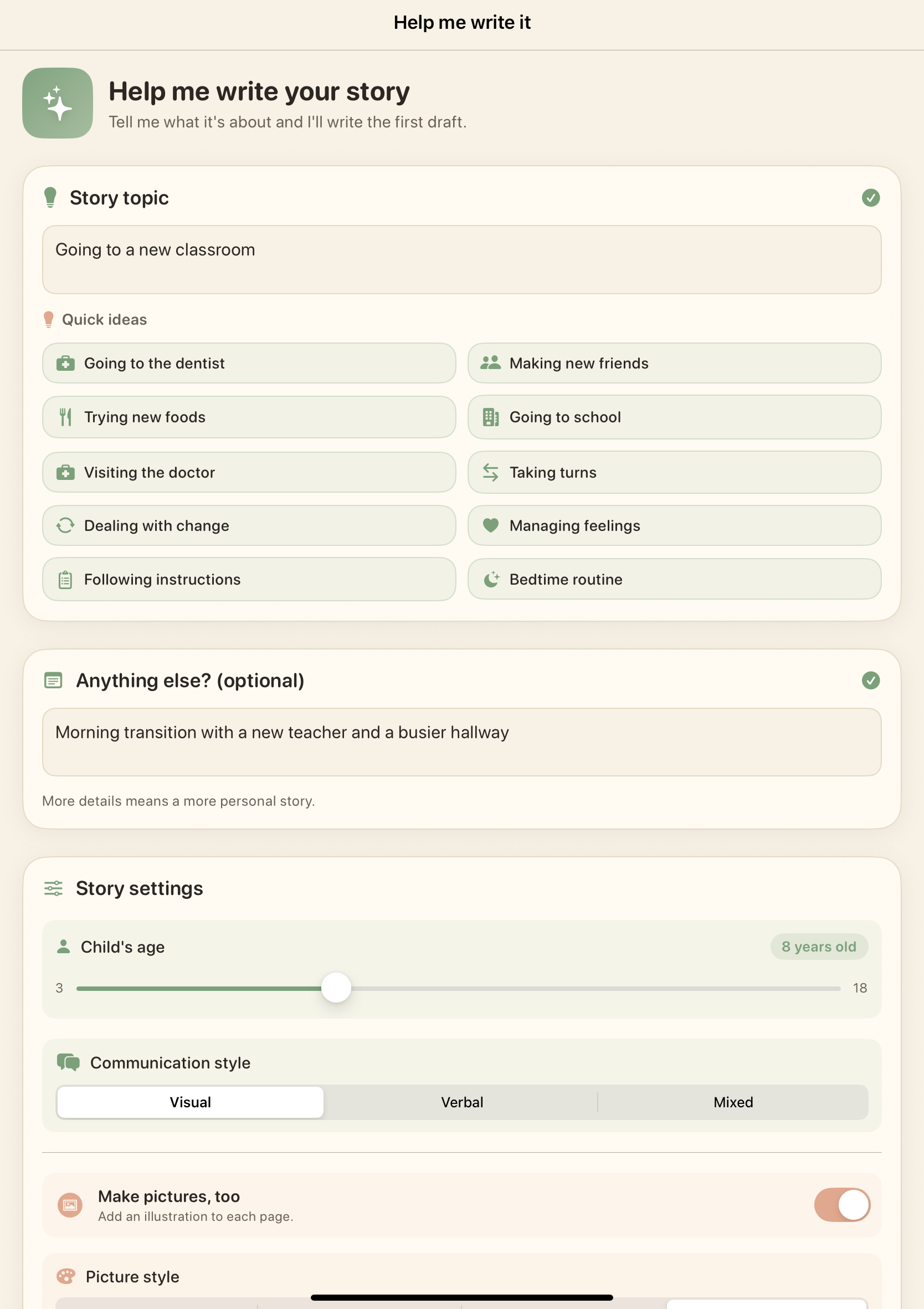}{(a) AI draft}\hfill
  \shotc{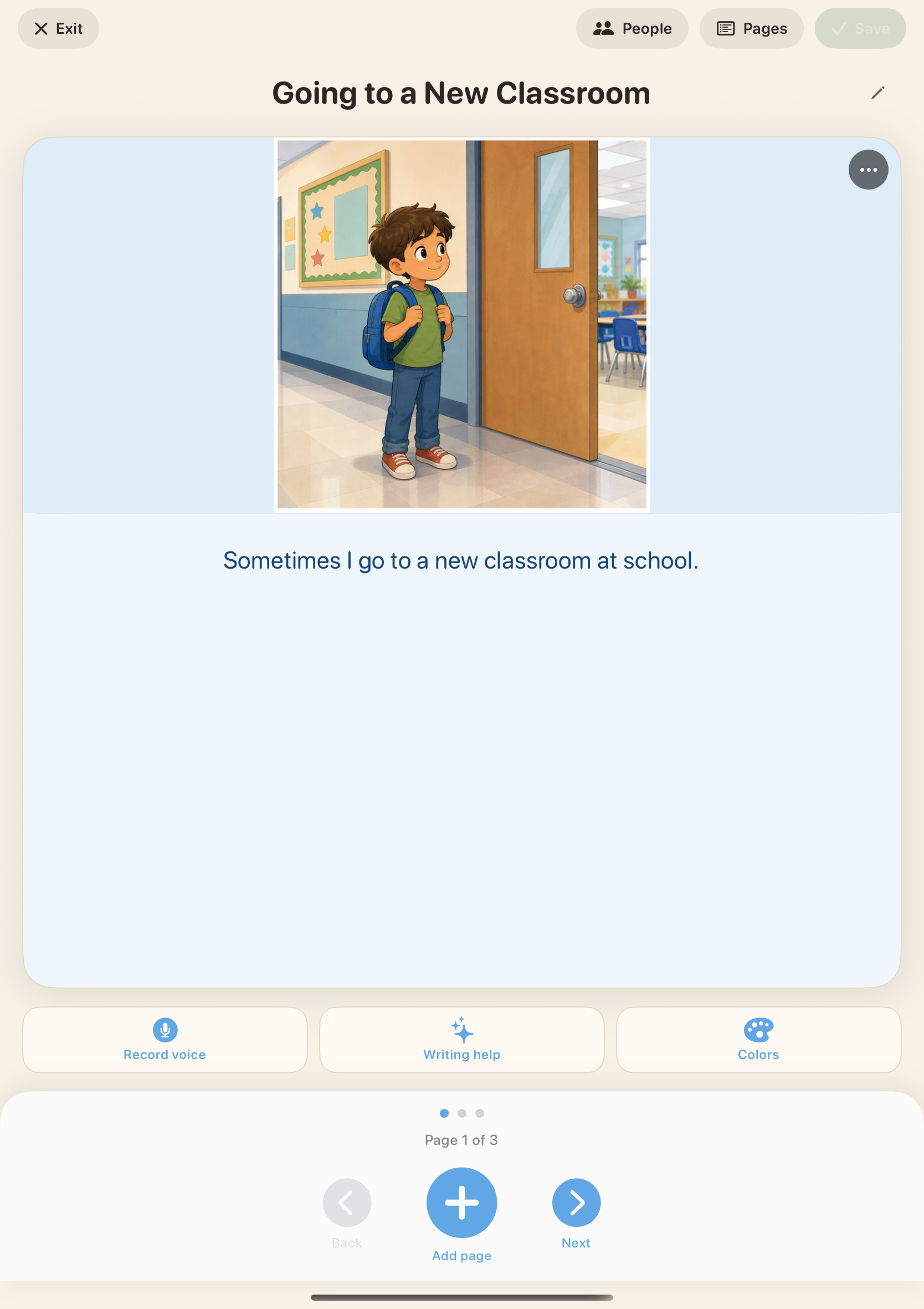}{(b) Editor}\hfill
  \shotc{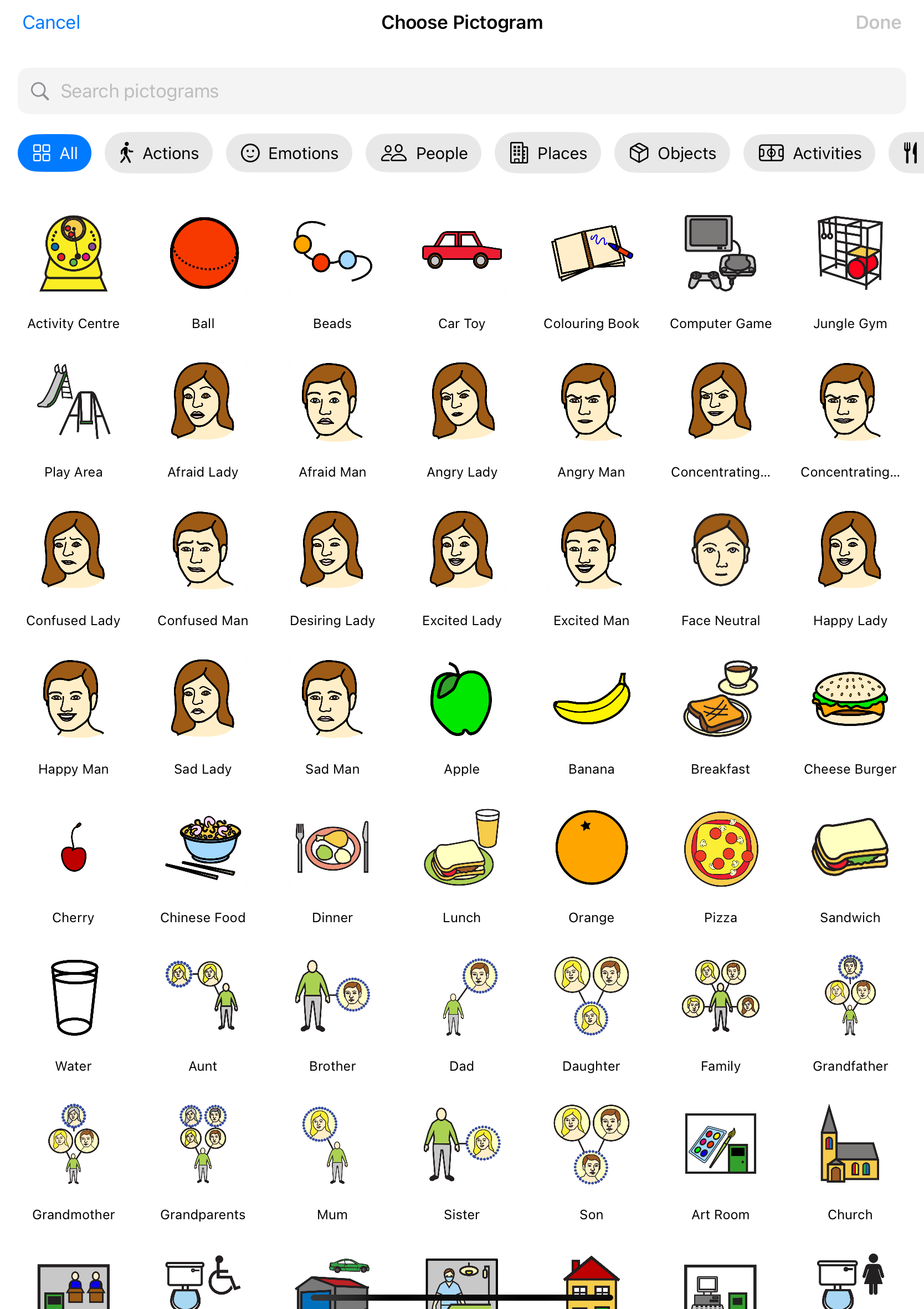}{(c) Pictograms}\hfill
  \shotc{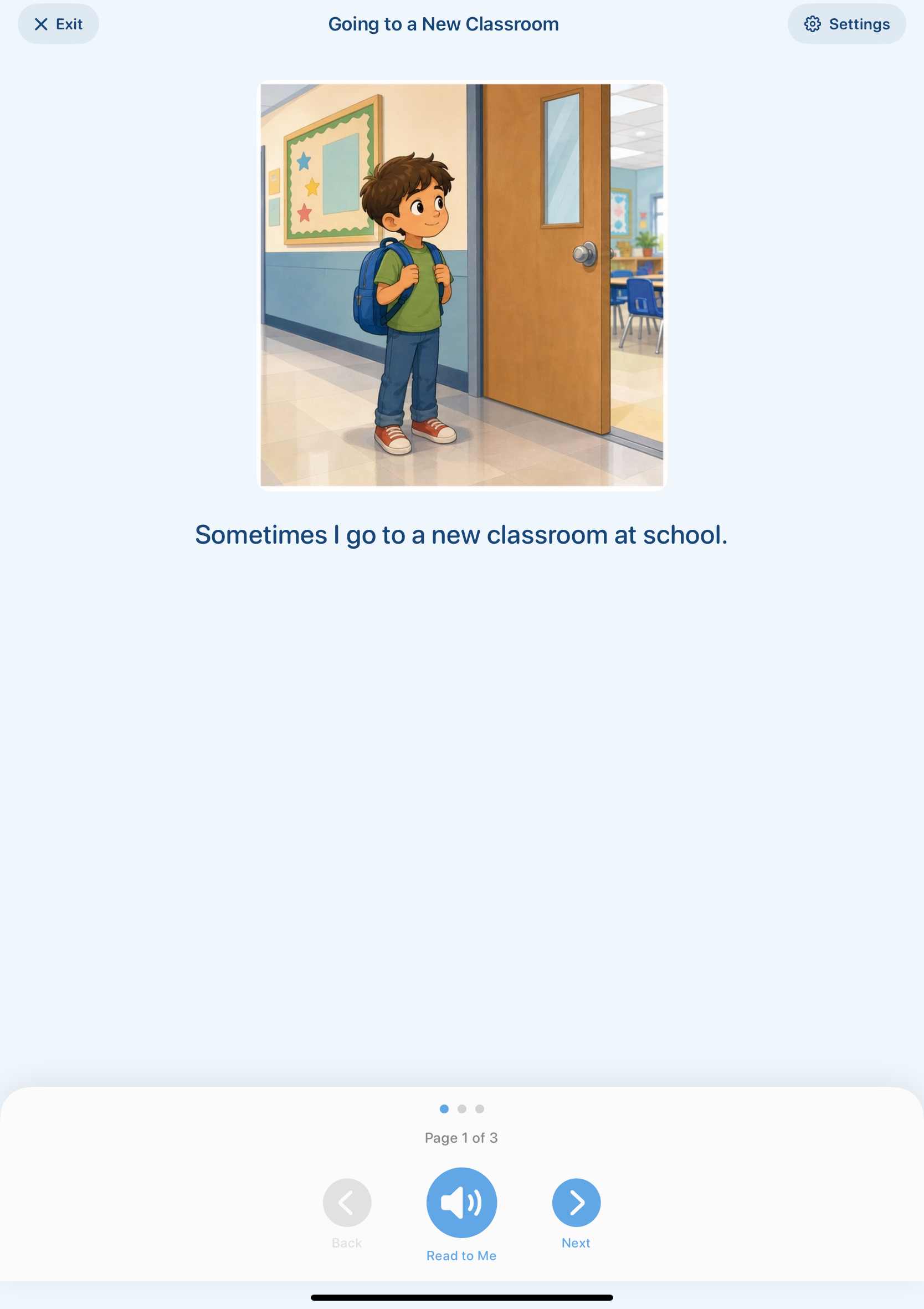}{(d) Reader}\hfill
  \shotc{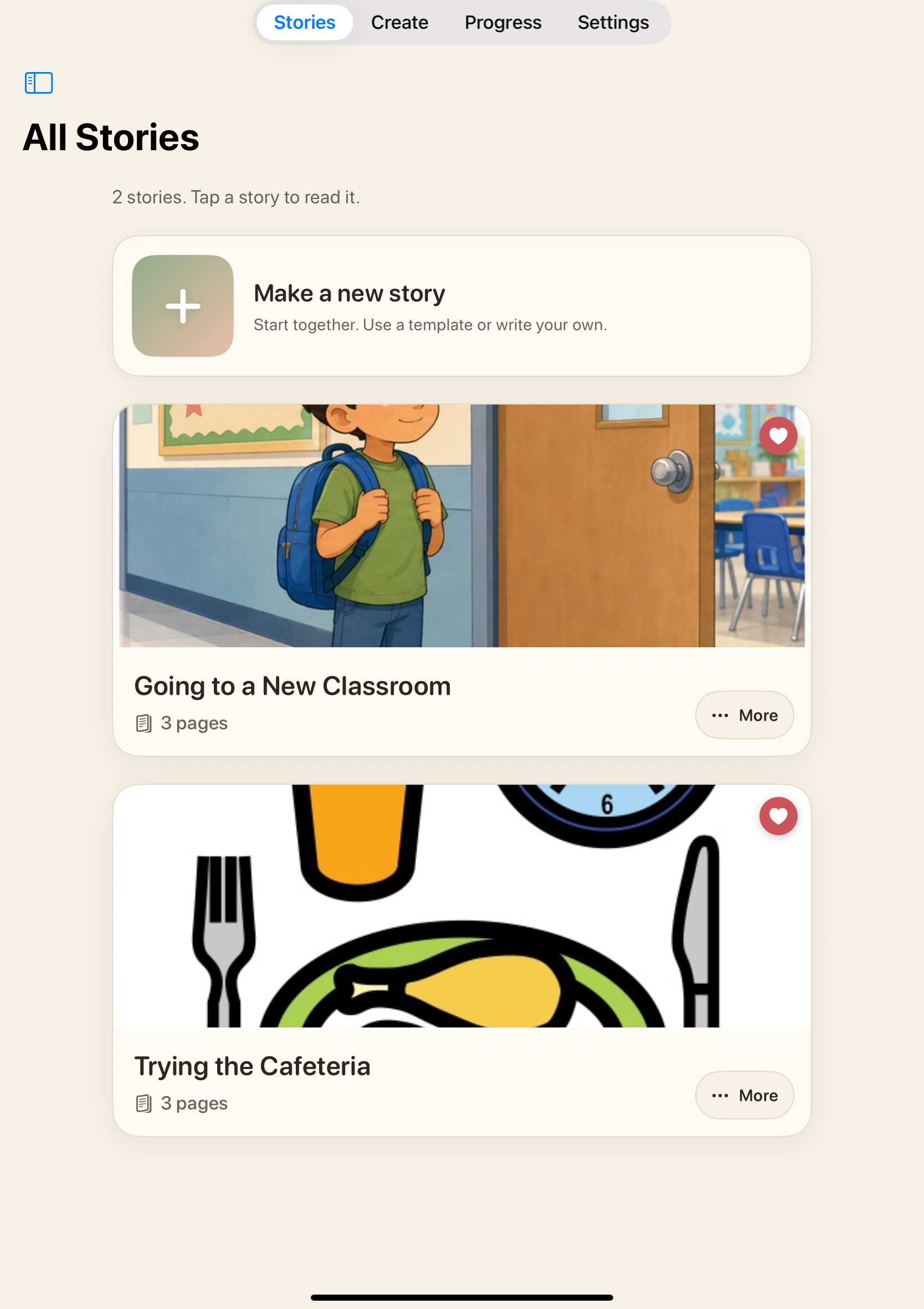}{(e) Library}\hfill
  \shotc{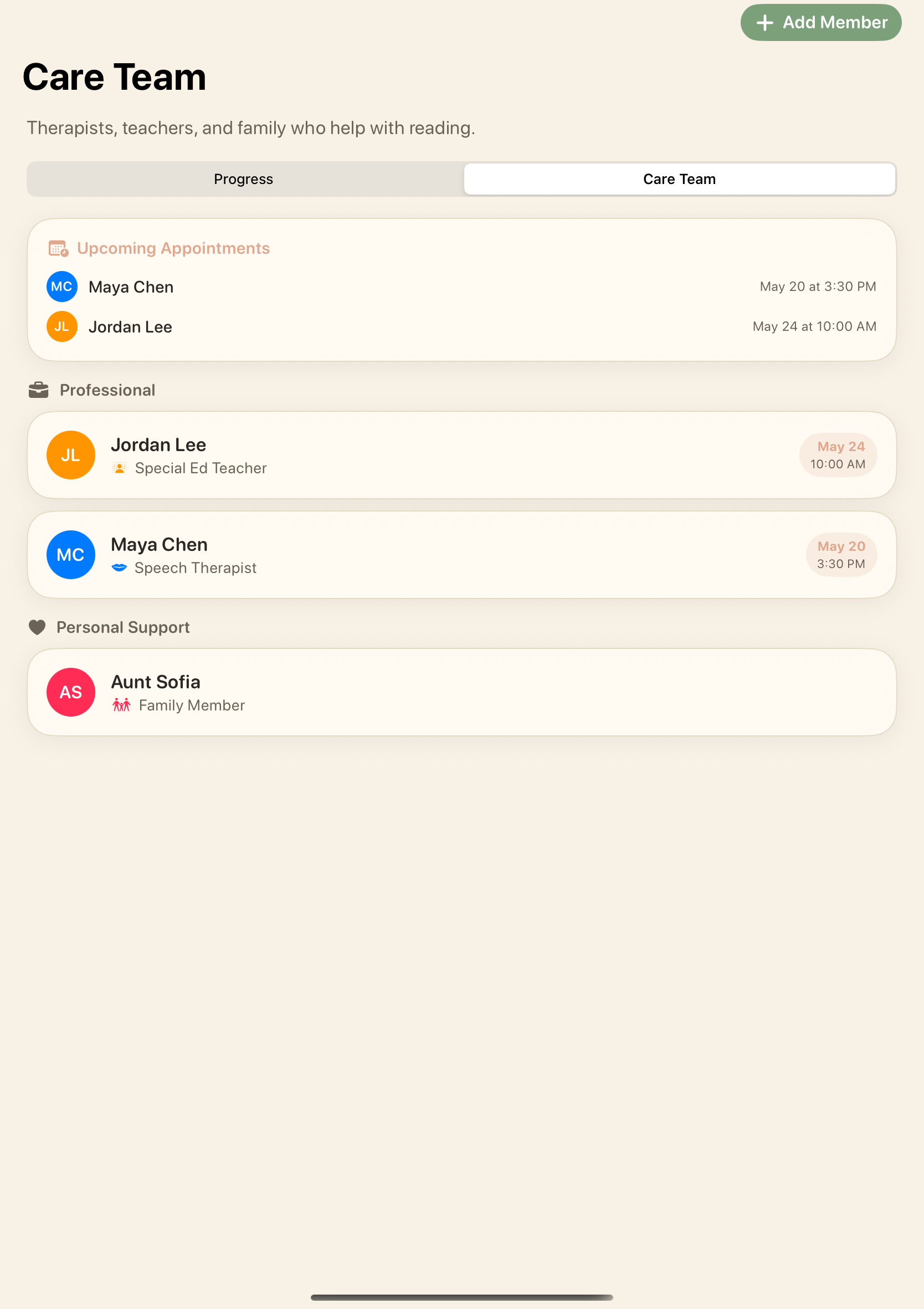}{(f) Care team}
  \caption{Screens attendees can try in \sysname{}, from authoring through
  reading and sharing: (a) draft a story with AI from a topic, the child's age,
  and a communication style; (b) edit a page, record a voice, get writing help,
  and choose colors; (c) pick an AAC pictogram; (d) read the story with a
  \emph{Read to Me} button; (e) browse the library; and (f) manage the care team.
  All content shown is synthetic example data.}
  \label{fig:shots}
  \Description{Six iPad screenshots. (a) An AI-assisted draft form with a story
  topic field, quick-idea buttons, a child's age slider, and a communication
  style choice of visual, verbal, or mixed. (b) A page editor showing an
  illustrated page with the line ``Sometimes I go to a new classroom at school''
  and controls labeled Record voice, Writing help, and Colors. (c) A pictogram
  picker titled Choose Pictogram with category tabs and a grid of augmentative
  and alternative communication (AAC) symbols.
  (d) A reader showing one story page with a Read to Me button and a page
  indicator. (e) A story library titled All Stories that lists example stories
  and a Make a new story button. (f) A care team screen listing a speech
  therapist, a special-education teacher, and a family member.}
\end{figure*}

%% file: sections/04-study.tex
\section{Preliminary Study with Four Parents}
\label{sec:study}

We ran a small, within-subjects study with four parents of autistic children
(\textit{n}~=~4). We recruited through social media research channels focused on neurodivergence
and through clinical-organization networks, then screened and scheduled
respondents. Each parent created two stories on a topic of their own
choosing, one by hand,
using the app's manual authoring, and one with AI assistance, with the order
counterbalanced. Their children were all male, aged 4, 10, 11, and 18, and two
communicated using augmentative and alternative communication (AAC). The topics the parents chose reflected everyday needs:
taking a shower, spending a weekend with grandparents, meeting a new babysitter,
and the last day of school before summer.

We conducted all four sessions in person, three in a campus meeting room and
one in a participant's home, and each lasted at least 75 minutes. An Institutional
Review Board approved the protocol; participants gave written
informed consent and each received a \$40 gift card. We recorded interaction
telemetry only with consent, storing a de-identified identifier rather than a
name, and we asked parents not to type identifying details into cloud prompts. After the session, each parent completed the System Usability
Scale (SUS), which we read using its standard adjective labels such as ``good''
and ``excellent''~\cite{brooke1996sus,bangor2009sus}; a short
technology-acceptance questionnaire that included an item on how much control
they felt over the AI's output~\cite{davis1989tam}; and a brief trust question
after each authoring task.

We also analyzed the stories themselves. Because the app records AI-generated
text but not text typed by hand, we reconstructed each saved story from the
session screen recordings so we could code both paths the same way. Two researchers coded
every sentence of the ten saved story versions (each participant's by-hand and AI-assisted story, plus two edited AI drafts) as descriptive (a fact or the
child's own feeling) or an instruction, following Reynhout and
Carter~\cite{reynhout2006sentence}. Carol Gray's guidelines define a Social Story across ten
criteria~\cite{gray2023sscriteria}. We coded only the ones a single saved story
reveals in its text:
\begin{itemize}
  \item \textbf{Structure:} a title and a clear beginning, middle, and end,
  built from describing rather than instructing sentences.
  \item \textbf{Perspective and voice:} first person or about the child, patient
  and positive, never addressed to the child as ``you.''
  \item \textbf{A humble, accurate tone:} the story does not assume how the child
  feels.
  \item \textbf{Mostly describing:} the story instructs the child at most once.
\end{itemize}
The remaining criteria lie outside what a one-session study of saved text can
judge, such as gathering information, tailoring the story to the child, and
reviewing it with the child. The second researcher coded from a packet that hid which
path produced each story; because both of us had run the sessions, we report
inter-coder agreement (Cohen's kappa 0.80 over 114 sentences) rather than claiming
a fully masked study.

\section{Findings}
\label{sec:findings}

\subsection{Parents accepted the app}
\label{sec:f-acceptability}
All four parents scored the app at or near the top of our usability and
acceptance scales. The mean SUS score was 95.6 (individual scores
90, 100, 100, 92.5), in the highest adjective band (``excellent'' to ``best
imaginable''), and mean technology acceptance was 6.71 of 7. Parents especially
valued being able to personalize a story, keep control of the wording, and record
their own voice.

Parents rated their trust in the AI as a writing tool at baseline, after the AI
task, and at session end; it stayed high but conditional. The top of the
scale means ``review and lightly edit,'' not uncritical acceptance, and two
parents said as much. Three parents' ratings did not move: two held at the top
(P01, P02) and one a step below (P03), who reserved that gap for child-specific
corrections she made by hand. Only P04's number moved, easing from 5 to 4 after
she saw the AI draft. She tied the change to fit, not safety: the draft described
a generic child rather than hers, and she expected her trust to rise with a saved
profile of her child. The flat numbers hid concerns the single trust question could not separate.
Personalization was a shared reservation, but it moved the score only for P04.
Trust in images diverged from trust in text: P02 placed text at 5 and images at 3,
and P01 kept her rating yet declined to upload a photo of her child. Privacy was
the binding caveat for P01 and P02 but a non-concern for P03. This hints that the trust number may track acceptance more than quality: a draft a
parent trusted and saved could still fall short of the guidelines, which is where
we turn next.

\subsection{How well the stories followed Carol Gray's guidelines}
\label{sec:f-gap}
We coded each story against Carol Gray's guidelines, and the two paths diverged sharply. Every AI-generated
draft fell short, while three of the four by-hand stories met the guidelines.
Most AI drafts kept the overall balance, with four to seven describing sentences
for each instruction; only P01's draft, at three to one, fell below the
four-to-one mark. Yet every draft broke the stricter limit of at most one
instruction, containing two to four instructions each. The binding rule was the one-instruction limit, not the overall
balance, a pattern echoing expert comparisons of AI and human-written
stories~\cite{aksoy2026aivsteachers}.

Problems entered through both paths, not only the AI: parents introduced a
``you'' address and a ``should,'' and the one enhancement a parent
accepted added a third instruction. Notably, one by-hand story written entirely
in the third person still met the guidelines, a reminder that the rules are about
perspective and balance, not first person in particular.

\subsection{Drafts that assumed how the child felt}
\label{sec:f-presumptive}
AI drafts also stated how the child would feel as if it were certain, with lines
such as ``I feel calm and curious about what will happen today.'' Stated as
fact, this breaks the humble, accurate tone criterion; Gray's advice is to soften
such a line into a possibility, for example ``I might
feel happy''~\cite{gray2010new,gray2023notsocialstory}. Parents named the
discomfort. P01 was uneasy at the phrasing ``I can show how I feel right now,''
noting that for an autistic child ``how they show their feelings might be
different than how they are feeling,'' which she tied to concerns about applied
behavior analysis. P02 found a declarative ``I will'' too strong and preferred
``I could try it.'' P03, whose child is non-speaking, said ``it's wrong in all
levels for me to try to translate what he's thinking and what he's feeling,'' a
stance that resonates with the double empathy problem~\cite{milton2012doubleempathy}.
Our prompts steer the model toward Gray's rules but not toward softening such
statements, a gap that generation or in-editor guidance could close. We read
these as illustrative, emerging themes, not a finished qualitative analysis.

%% file: sections/07-conclusion.tex
\section{Discussion and Conclusion}
\label{sec:discussion}

Our study points to two preliminary findings. First, the parents in our study
readily accepted the app: they rated it highly and valued the personalization,
control, and voice it gave them (Section~\ref{sec:f-acceptability}). Second, that acceptance does
not by itself produce a well-formed story: AI drafts, and some by-hand stories,
drifted from Carol Gray's writing guidelines, a pattern consistent with expert
comparisons of AI and human-written stories~\cite{aksoy2026aivsteachers}.
Caregiver-facing tools such as AutiHero help parents generate and edit stories
and look for qualities like literal language and real-world grounding, but they
do not formally enforce Carol Gray's criteria, including the
one-instruction cap~\cite{lee2026autihero}. We add that the gap appears in the
very drafts parents save, which is what a child ends up reading.

Our study is small and preliminary. With four self-selected parents it shows how
the app behaves, not how well it helps children, and the uniformly high usability and
acceptance scores cannot separate the app from a baseline. Our main finding
about story quality rests on our own manual sentence coding, which agreed at a
high level (Section~\ref{sec:study}). We judged only the criteria a single saved
story reveals; guidelines that span many stories or concern how a story is shared with
a child are beyond a one-session study. The clearest next step is writing
guidance built into the editor. Because problems came through both the AI and the
parent, it should apply to both and check the stricter one-instruction limit,
not only the overall balance. Other directions include clearer messages when
image generation fails; separate trust questions for text, images, child-fit, and
data handling; and grounding generation in a saved, on-device profile of the
child~\cite{rag-lewis2020,smollm3}. We present this guidance as a design
direction, not an implemented feature, and offer \sysname{} as a step toward
tools that help caregivers keep their stories well-formed.

%% file: references.bib
@incollection{brooke1996sus,
  author    = {Brooke, John},
  title     = {{SUS}: A ``Quick and Dirty'' Usability Scale},
  booktitle = {Usability Evaluation in Industry},
  editor    = {Jordan, Patrick W. and Thomas, Bruce and Weerdmeester, Bernard A. and McClelland, Ian L.},
  publisher = {Taylor \& Francis},
  year      = {1996},
  pages     = {189--194},
}

@misc{coppa,
  author    = {{Federal Trade Commission}},
  title     = {Children's Online Privacy Protection Act ({COPPA})},
  year      = {1998},
  howpublished = {\url{https://www.ftc.gov/legal-library/browse/rules/childrens-online-privacy-protection-rule-coppa}},
  note      = {Accessed June 2026.}
}

@book{gray2010new,
  author    = {Gray, Carol},
  title     = {The New Social Story Book},
  publisher = {Future Horizons},
  year      = {2010},
  edition   = {10th Anniversary},
}

@article{graygarand1993,
  author    = {Gray, Carol A. and Garand, Joy D.},
  title     = {Social Stories: Improving Responses of Students with Autism with Accurate Social Information},
  journal   = {Focus on Autistic Behavior},
  year      = {1993},
  volume    = {8},
  number    = {1},
  pages     = {1--10},
}

@misc{apple-accessibility,
  author       = {{Apple}},
  title        = {Human Interface Guidelines: Accessibility},
  year         = {2024},
  howpublished = {\url{https://developer.apple.com/design/human-interface-guidelines/accessibility}},
  note         = {Accessed June 2026.}
}

@article{bangor2009sus,
  author    = {Bangor, Aaron and Kortum, Philip T. and Miller, James A.},
  title     = {Determining What Individual {SUS} Scores Mean: Adding an Adjective Rating Scale},
  journal   = {Journal of Usability Studies},
  year      = {2009},
  volume    = {4},
  number    = {3},
  pages     = {114--123},
}

@article{davis1989tam,
  author    = {Davis, Fred D.},
  title     = {Perceived Usefulness, Perceived Ease of Use, and User Acceptance of Information Technology},
  journal   = {MIS Quarterly},
  year      = {1989},
  volume    = {13},
  number    = {3},
  pages     = {319--340},
  doi       = {10.2307/249008},
}

@inproceedings{ssgen2025,
  author    = {Feng, Yi and Song, Mingyang and Wang, Jiaqi and Chen, Zhuang and Bi, Guanqun and Huang, Minlie and Jing, Liping and Yu, Jian},
  title     = {{SS-GEN}: A Social Story Generation Framework with Large Language Models},
  booktitle = {Proceedings of the AAAI Conference on Artificial Intelligence},
  year      = {2025},
  volume    = {39},
  pages     = {1300--1308},
  doi       = {10.1609/aaai.v39i2.32119},
}

@misc{gray2023sscriteria,
  author    = {Gray, Carol and Faherty, Catherine and Timmins, Siobhan and Lanou, Aaron},
  title     = {The {Social Stories} 10.4 Criteria},
  year      = {2023},
  howpublished = {Carol Gray Social Stories},
  url       = {https://carolgraysocialstories.com/social-stories/social-stories-10-4-updates/},
}

@misc{gray2023notsocialstory,
  author    = {Gray, Carol},
  title     = {It's Not a {Social Story} if{\ldots} A Preliminary Screening Instrument},
  year      = {2023},
  howpublished = {Carol Gray Social Stories},
}

@misc{lora-hu,
  author       = {Hu, Edward J. and Shen, Yelong and Wallis, Phillip and Allen-Zhu, Zeyuan and Li, Yuanzhi and Wang, Shean and Wang, Lu and Chen, Weizhu},
  title        = {{LoRA}: Low-Rank Adaptation of Large Language Models},
  year         = {2021},
  howpublished = {arXiv preprint},
  eprint       = {2106.09685},
  archivePrefix= {arXiv},
  primaryClass = {cs.CL},
}

@misc{mlx-framework,
  author       = {Hannun, Awni and Digani, Jagrit and Katharopoulos, Angelos and Collobert, Ronan},
  title        = {{MLX}: Efficient and flexible machine learning on Apple silicon},
  year         = {2023},
  howpublished = {Apple Machine Learning Research},
  url          = {https://github.com/ml-explore/mlx},
}

@misc{lee2026autihero,
  author       = {Lee, Jungeun and Lee, Kyungah and Hwang, Inseok and Park, SoHyun and Kim, Young-Ho},
  title        = {{AutiHero}: Engaging Parents in Creating Personalized, Multi-path Social Narratives for Autistic Children},
  year         = {2025},
  eprint       = {2509.17608},
  archivePrefix= {arXiv},
  primaryClass = {cs.HC},
  url          = {https://arxiv.org/abs/2509.17608},
}

@article{reynhout2006sentence,
  author    = {Reynhout, Georgina and Carter, Mark},
  title     = {{Social Stories} for Children with Disabilities},
  journal   = {Journal of Autism and Developmental Disorders},
  year      = {2006},
  volume    = {36},
  number    = {4},
  pages     = {445--469},
  doi       = {10.1007/s10803-006-0086-1},
}

@inproceedings{bookmate2023,
  author    = {Bhati, Deepshikha and Guercio, Angela and Rossano, Veronica and Francese, Rita},
  title     = {{BookMate}: Leveraging Deep Learning to Empower Caregivers of People with {ASD} in Generation of Social Stories},
  booktitle = {2023 27th International Conference Information Visualisation (IV)},
  year      = {2023},
  pages     = {403--408},
  publisher = {IEEE},
  doi       = {10.1109/IV60283.2023.00074},
}

@article{aksoy2026aivsteachers,
  author  = {Aksoy, Samet and {\"O}zt{\"u}rk, Halil and Korkut, Berfin and Do{\u{g}}an, I{\c{s}}{\i}l {\"O}nal and Do{\u{g}}an, Suphi {\"U}lk{\"u}},
  title   = {Artificial Intelligence Versus Pre-Service Teachers: A {Social Story} Comparison},
  journal = {Buca Faculty of Education Journal},
  year    = {2026},
  number  = {67},
  pages   = {250--273},
  url     = {https://dergipark.org.tr/en/pub/deubefd/article/1731722},
  note    = {Accessed June 2026.},
}

@misc{magicschool-socialstories,
  author       = {{MagicSchool AI}},
  title        = {Social Stories Generator},
  year         = {2025},
  howpublished = {\url{https://www.magicschool.ai/tools/social-stories-generator}},
  note         = {Accessed June 2026.}
}

@misc{socialstorycreator,
  author       = {{Social Story Creator}},
  title        = {Social Story Creator: Empowering Neurodiverse Learners with {AI}},
  year         = {2025},
  howpublished = {\url{https://www.socialstorycreator.app}},
  note         = {Accessed June 2026.}
}

@misc{smollm3,
  author       = {{Hugging Face}},
  title        = {{SmolLM3}: A 3B Fully Open Small Language Model},
  year         = {2025},
  howpublished = {\url{https://huggingface.co/HuggingFaceTB/SmolLM3-3B}},
  note         = {Accessed June 2026.}
}

@inproceedings{rag-lewis2020,
  author       = {Lewis, Patrick and Perez, Ethan and Piktus, Aleksandra and Petroni, Fabio and Karpukhin, Vladimir and Goyal, Naman and K{\"u}ttler, Heinrich and Lewis, Mike and Yih, Wen-tau and Rockt{\"a}schel, Tim and Riedel, Sebastian and Kiela, Douwe},
  title        = {Retrieval-Augmented Generation for Knowledge-Intensive {NLP} Tasks},
  booktitle    = {Advances in Neural Information Processing Systems (NeurIPS)},
  volume       = {33},
  pages        = {9459--9474},
  year         = {2020},
}

@misc{mulberrysymbols,
  author       = {Paxton, Garry},
  title        = {{Mulberry Symbols}},
  year         = {2019},
  howpublished = {\url{https://mulberrysymbols.org}},
  note         = {Open {AAC} symbol set, {CC BY-SA} 4.0. Accessed June 2026.}
}

@inproceedings{chen2025characterizing,
  author       = {Chen, Jiaju and Tang, Minglong and Lu, Yuxuan and Yao, Bingsheng and Fan, Elissa and Ma, Xiaojuan and Xu, Ying and Wang, Dakuo and Sun, Yuling and He, Liang},
  title        = {Characterizing {LLM}-Empowered Personalized Story Reading and Interaction for Children: Insights From Multi-Stakeholder Perspectives},
  booktitle    = {Proceedings of the 2025 CHI Conference on Human Factors in Computing Systems (CHI '25)},
  year         = {2025},
  doi          = {10.1145/3706598.3713275},
}

@article{smith2021digitally,
  author       = {Smith, Elizabeth and Constantin, Aurora and Johnson, Hilary and Brosnan, Mark},
  title        = {Digitally-Mediated {Social Stories} Support Children on the Autism Spectrum Adapting to a Change in a `Real-World' Context},
  journal      = {Journal of Autism and Developmental Disorders},
  volume       = {51},
  pages        = {514--526},
  year         = {2021},
  doi          = {10.1007/s10803-020-04558-5},
}

@misc{nguyen2024slmsurvey,
  author       = {Nguyen, Chien Van and Shen, Xuan and Aponte, Ryan and others},
  title        = {A Survey of Small Language Models},
  year         = {2024},
  eprint       = {2410.20011},
  archivePrefix= {arXiv},
  primaryClass = {cs.CL},
}

@article{test2011comprehensive,
  author       = {Test, David W. and Richter, Sharon and Knight, Victoria and Spooner, Fred},
  title        = {A Comprehensive Review and Meta-Analysis of the {Social Stories} Literature},
  journal      = {Focus on Autism and Other Developmental Disabilities},
  volume       = {26},
  number       = {1},
  pages        = {49--62},
  year         = {2011},
  doi          = {10.1177/1088357609351573},
}

@article{milton2012doubleempathy,
  author       = {Milton, Damian E. M.},
  title        = {On the ontological status of autism: the `double empathy problem'},
  journal      = {Disability \& Society},
  volume       = {27},
  number       = {6},
  pages        = {883--887},
  year         = {2012},
  doi          = {10.1080/09687599.2012.710008},
}

@article{wobbrock2016contributions,
  author  = {Wobbrock, Jacob O. and Kientz, Julie A.},
  title   = {Research Contributions in Human-Computer Interaction},
  journal = {Interactions},
  year    = {2016},
  volume  = {23},
  number  = {3},
  pages   = {38--44},
  doi     = {10.1145/2907069},
}

@article{castillo2026panama,
  author  = {Castillo, Elizabeth del Carmen and Alvarado Latino, Debbie and Fonseca Sanchez, Cecilia Aracelly and Zolyomi, Annuska},
  title   = {Adaptive and Storytelling Practices of {Panamanian} Autism Families: Towards Culturally-Situated Digital Storytelling},
  journal = {Proceedings of the ACM on Human-Computer Interaction},
  year    = {2026},
  volume  = {10},
  number  = {1},
  pages   = {1--30},
  doi     = {10.1145/3799440},
}
